\documentclass[aps,pra,preprint,superscriptaddress,longbibliography]{revtex4-2}

\usepackage{amsmath,amsthm,amsfonts,amssymb}
\usepackage{bm}
\usepackage{xcolor,graphicx}
\usepackage[colorlinks=true,linkcolor=blue,citecolor=blue,urlcolor=blue]{hyperref} %para ligar las referencias

\begin{document}

\title{Limits to simultaneous mechanical cooling through a single optical mode}

    \author{{M.} {Darvishi}}
    \affiliation{Department of Physics and Astronomy, University of New Mexico, Albuquerque, New Mexico 87131, USA.}
    \author{{B.~M.} {Rodr\'iguez-Lara}}% ORCID:0000-0002-7014-0450
    \email[e-mail: ]{blas.rodriguez@gmail.com}
    \affiliation{Universidad Polit\'ecnica Metropolitana de Hidalgo, Tolcayuca, Hidalgo 43860, Mexico.}

\begin{abstract}
Suppressing the thermal fluctuations of mechanical modes below one phonon opens their motion to quantum science and technology applications.
We derive a lower bound on the mean fluctuation occupations of two mechanical modes sharing one optical mode with parametric amplification and pump-phase noise.
For Brownian reservoirs and fixed mechanical parameters and coupling ratios, we determine the mechanical frequency separation below which simultaneous subphonon cooling cannot occur and the pump-phase-noise threshold for this cooling.
Using published parameters, we show that parametric amplification provides simultaneous subphonon cooling where driving alone cannot at equal or lower cavity-drive power.
For noiseless parametric amplification, our optimized fluctuation occupations lie close to twice our lower bound near mechanical degeneracy, analogous to the damping-dependent limit in single-mode sideband cooling.
Our results may help assess the feasibility and noise tolerance of protocols requiring simultaneous mechanical fluctuations below one phonon.
\end{abstract}

\maketitle
\clearpage
%%%%%%%%%%%%%%%%%%%%%%% Main Body %%%%%%%%%%%%%%%%%%%%%%%

%%%%%%%%%%%%%%%%%%%%%%%
\section{Introduction}
\label{sec:Sec1}
%%%%%%%%%%%%%%%%%%%%%%%
Quantum optomechanics uses light to control and measure mechanical motion~\cite{Aspelmeyer2014p1391,Millen2020p026401,Barzanjeh2022p15}. Its applications in quantum science and technology, including precision sensing~\cite{Krause2012p768,Li2021p2799,Liu2026p011307}, quantum state engineering~\cite{Riedinger2018p473,Hauer2023p213604,Dania2025p1603}, quantum control~\cite{VenturaVelazquez2019p4382,Halaski2024p013512,Diamandi2025p1482}, and quantum computing~\cite{Stannigel2012p013603,Rips2013p120503,Pavlovich2026p010316}, require the suppression of mechanical thermal fluctuations.
Single-mode sideband and feedback cooling suppress mechanical fluctuations in theory~\cite{Marquardt2007p093902,WilsonRae2007p093901,Genes2008p033804,Jacobs2015p043812}, with experiments achieving occupations below one phonon in trapped ions~\cite{Diedrich1989p403}, solid-state resonators coupled to optical modes~\cite{Chan2011p89,Rossi2018p53} or superconducting microwave circuits~\cite{Teufel2011p359,Clark2017p191}, and optically levitated nanoparticles~\cite{Delic2020p892,Tebbenjohanns2021p378}.
Simultaneous cooling of two mechanical modes supports quantum protocols involving both motions, including mechanical entanglement~\cite{OckeloenKorppi2018p478} and optical squeezing~\cite{Malekzadeh2025p474}, but sharing one optical mode restricts cooling as their mechanical frequencies converge~\cite{Genes2008p095009,Shkarin2014p013602,OckeloenKorppi2019p023826}.

For two mechanical modes coupled by radiation pressure to one optical mode, their collective motion separates into bright and dark combinations~\cite{Genes2008p095009, dong2012optomechanical, Shkarin2014p013602}.
Only the bright mode couples directly to the optical mode; its excitation exchange with the dark mode weakens as the mechanical frequencies converge~\cite{OckeloenKorppi2019p023826}, restricting simultaneous cooling to a heating-dependent frequency window~\cite{Toros2021p023071,Piotrowski2023p1009}.
Optical control includes feedback cooling near degeneracy~\cite{Kralj2017p034014} and periodic modulation of the drive~\cite{Mari2009p213603}, although dark modes also restrict multimode cold damping~\cite{Sommer2019p203605}.
Other schemes use additional optical channels~\cite{Huang2022p013526,Liu2022p053518}, reservoir engineering~\cite{Naseem2021p95}, phase-dependent phonon exchange~\cite{Lai2020p011502}, mechanical-frequency modulation~\cite{Yang2022p20135}, cross-Kerr interactions~\cite{Wen2022p5529}, optical and mechanical nonlinearities~\cite{Chu2024p033509}, or Coulomb interactions~\cite{Zhang2026p2360}.
An experiment has demonstrated dark-mode breaking through a second optical mode~\cite{Cao2025p043601}.
Optical parametric amplification (OPA) modifies the optical response through gain and pump phase to improve cooling~\cite{Huang2009p013821}, enhance interactions with phase-matched dissipation~\cite{Lu2015p093602}, and suppress Stokes heating beyond the resolved-sideband regime~\cite{Asjad2019p32427,Gan2019p1900120,Lau2020p103602}.
OPA-assisted cooling extends to two mechanical modes sharing an optical mode~\cite{Yang2021p065203,Yang2022p2100494} and resonators with direct mechanical exchange~\cite{Liu2021p2100074}, but amplification of one shared optical mode preserves the dark-mode restriction and introduces sensitivity to pump-phase noise.

Pump-phase noise produces gain-dependent radiation-pressure fluctuations, studied in single-mirror cooling~\cite{Farman2013p1898}, cooling with linear and quadratic optomechanical coupling~\cite{He2024p1140}, and force sensing~\cite{Mehmood2019p095502}, distinct from the coherent-drive phase noise that also limits optomechanical cooling~\cite{Diosi2008p021801,Rabl2009p063819,Yin2009p033821,Phelps2011p063838}.
Simultaneous cooling requires controls that balance noiseless cooling against this gain-dependent heating.
Neither the cooling-window rate arguments nor the individual control schemes give an occupation bound covering stationary and periodic optical control at fixed mechanical parameters and coupling ratios.
General limits for periodically driven linear quantum refrigerators address reservoir heat currents and low-temperature heating~\cite{Freitas2017p012146}, but do not determine which local mechanical occupations are inaccessible when only the bright mode couples directly to the optical mode.

We derive a lower bound on the mean fluctuation occupations of two mechanical modes sharing one optical mode with OPA and pump-phase noise.
Starting from the model in Sec.~\ref{sec:Sec2} and the linearized dynamics in Sec.~\ref{sec:Sec3}, we obtain explicit exchange and frequency-separation exclusion boundaries in Sec.~\ref{sec:Sec4} for Brownian reservoirs and fixed mechanical parameters and coupling ratios.
In Sec.~\ref{sec:Sec5}, we calculate the pump-phase-noise threshold from the occupation margin below one phonon and the response to the full noise spectrum.
Using published parameters in Sec.~\ref{sec:Sec6}, we show simultaneous subphonon cooling with amplification where driving alone fails at equal or lower cavity-drive power, observe noiseless occupations near twice our bound close to mechanical degeneracy, and improve noise tolerance through weaker gain.
We provide a summary of our results with their implications in Sec.~\ref{sec:Sec7}.

%%%%%%%%%%%%%%%%%%%%%%%
\section{Model}
\label{sec:Sec2}
\begin{figure}[!tbp]
	\centering
	\includegraphics[width=0.75	\columnwidth]{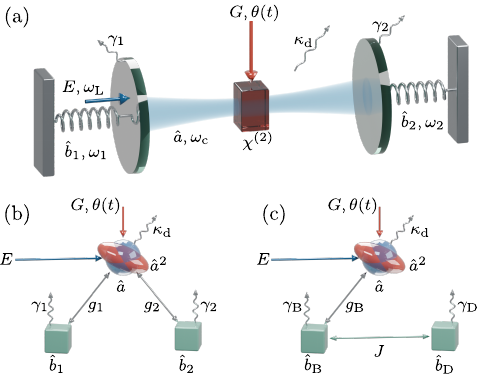}
	\caption{(a) Cavity with two movable mirrors and an OPA.
		Interaction schematics in (b) the laboratory mechanical modes and (c) the effective mechanical bright and dark modes.}
	\label{fig:Fig1}
\end{figure}

%%%%%%%%%%%%%%%%%%%%%%%
We consider a driven cavity containing a degenerate OPA, with one cavity mode coupled by radiation pressure to two mechanical resonators.
We illustrate the coupling through a cavity with two movable mirrors, Fig.~\ref{fig:Fig1}(a), whose displacements change the cavity resonance.
We drive the cavity with a laser of frequency $\omega_{\mathrm{L}}$ and power $P$ and pump the OPA at frequency $2 \omega_{\mathrm{L}}$.
We neglect phase noise of the cavity drive and retain the residual phase fluctuation of the OPA pump.

In the reference frame rotating at $\omega_{\mathrm{L}}$, we describe the system with the Hamiltonian~\cite{Huang2009p013821,Yang2021p065203},
\begin{align}
	\begin{aligned}
		\frac{1}{\hbar} \hat{H} =&~ \Delta_{\mathrm{c}} \hat{a}^{\dagger} \hat{a} + \sum_{j = 1}^{2} \omega_{j} \hat{b}_{j}^{\dagger} \hat{b}_{j} - \hat{a}^{\dagger} \hat{a} \sum_{j = 1}^{2} g_{j} \left( \hat{b}_{j} + \hat{b}_{j}^{\dagger} \right) \\
		&~ + i E \left( \hat{a}^{\dagger} - \hat{a} \right) + i G \left[ e^{i \theta ( t )} \hat{a}^{\dagger 2} - e^{- i \theta ( t )} \hat{a}^{2} \right] ,
	\end{aligned}
\end{align}
where $\Delta_{\mathrm{c}} = \omega_{\mathrm{c}} - \omega_{\mathrm{L}}$ is the detuning between the cavity resonance frequency $\omega_{\mathrm{c}}$ and the drive frequency, $\hat{a}$ is the cavity annihilation operator, $\omega_{j}$ and $\hat{b}_{j}$ are the mechanical frequencies and annihilation operators, and $g_{j}$ are the real single-photon optomechanical coupling strengths, Fig.~\ref{fig:Fig1}(b).
We choose the driving laser phase as the reference, making the coherent-drive amplitude $E = \sqrt{2 \kappa_{\mathrm{d}} P / ( \hbar \omega_{\mathrm{L}} )}$ real and nonnegative, where $\kappa_{\mathrm{d}}$ is the cavity amplitude decay rate, which we assume occurs through the driven port.
The OPA has real nonnegative gain $G$ and pump phase $\theta ( t ) = \theta_{0} + \vartheta ( t )$, with mean phase $\theta_{0}$ and fluctuation $\vartheta ( t )$.

We describe the residual pump phase as a stationary Ornstein--Uhlenbeck process, $\dot{\vartheta} = - \gamma_{\mathrm{P}} \vartheta + \sqrt{2 \Gamma_{\mathrm{P}}} \zeta$~\cite{Uhlenbeck1930p823, Gardiner2009}, with phase relaxation rate $\gamma_{\mathrm{P}}$, noise strength $\Gamma_{\mathrm{P}}$, and zero-mean classical Gaussian white noise $\zeta$, which we normalize through $\langle \zeta ( t ) \zeta ( t^{\prime} ) \rangle = \delta ( t - t^{\prime} )$, where $\delta(\cdot)$ is the Dirac delta.
We resolve the pump-phase fluctuations in angular frequency $\omega$ through the two-sided spectrum,
\begin{align}
	S_{\vartheta}^{( 2 )} \left( \omega \right) = \frac{2 \Gamma_{\mathrm{P}}}{\gamma_{\mathrm{P}}^{2} + \omega^{2}} ,
\end{align}
which we obtain by Fourier transforming the phase equation.
The stationary phase variance,
\begin{align}
	\left\langle \vartheta^{2} \right\rangle = \frac{1}{2 \pi} \int_{-\infty}^{\infty} S_{\vartheta}^{( 2 )} \left( \omega \right) d \omega = \frac{\Gamma_{\mathrm{P}}}{\gamma_{\mathrm{P}}} ,
\end{align}
must be much smaller than one for the small-phase expansion to hold.

In the collective bright and dark modes~\cite{Shkarin2014p013602,Yang2022p2100494},
\begin{align}
	\begin{aligned}
		\hat{b}_{\mathrm{B}} =&~ \frac{1}{g_{\mathrm{B}}} \left( g_{1} \hat{b}_{1} + g_{2} \hat{b}_{2} \right) , \\
		\hat{b}_{\mathrm{D}} =&~ \frac{1}{g_{\mathrm{B}}} \left( g_{2} \hat{b}_{1} - g_{1} \hat{b}_{2} \right) ,
	\end{aligned}
\end{align}
with collective optomechanical coupling strength,
\begin{align}
		g_{\mathrm{B}} = \sqrt{g_{1}^{2} + g_{2}^{2}},
\end{align}
 radiation pressure couples the optical cavity only to the bright mode, Fig.~\ref{fig:Fig1}(c),
\begin{align}
	\begin{aligned}
		\frac{1}{\hbar} \hat{H} =&~ \Delta_{\mathrm{c}} \hat{a}^{\dagger} \hat{a} + \sum_{\mu \in \{ B , D \}} \omega_{\mu} \hat{b}_{\mu}^{\dagger} \hat{b}_{\mu} \\
		&~ + J \left( \hat{b}_{\mathrm{B}}^{\dagger} \hat{b}_{\mathrm{D}} + \hat{b}_{\mathrm{D}}^{\dagger} \hat{b}_{\mathrm{B}} \right) - g_{\mathrm{B}} \hat{a}^{\dagger} \hat{a} \left( \hat{b}_{\mathrm{B}} + \hat{b}_{\mathrm{B}}^{\dagger} \right) \\
		&~ + i E \left( \hat{a}^{\dagger} - \hat{a} \right) + i G \left[ e^{i \theta ( t )} \hat{a}^{\dagger 2} - e^{- i \theta ( t )} \hat{a}^{2} \right] ,
	\end{aligned}
\end{align}
with bright and dark frequencies and mechanical-excitation-exchange coupling,
\begin{align}
	\begin{aligned}
		\omega_{\mathrm{B}} =&~ \frac{1}{g_{\mathrm{B}}^{2}} \left( g_{1}^{2} \omega_{1} + g_{2}^{2} \omega_{2} \right) , \\
		\omega_{\mathrm{D}} =&~ \frac{1}{g_{\mathrm{B}}^{2}} \left( g_{2}^{2} \omega_{1} + g_{1}^{2} \omega_{2} \right) , \\
		J =&~ \frac{g_{1} g_{2}}{g_{\mathrm{B}}^{2}} \left( \omega_{1} - \omega_{2} \right) ,
	\end{aligned}
\end{align}
which helps us identify weaker bright--dark excitation exchange as the resonator frequencies approach each other, slowing the transfer of dark-mode excitations to the bright mode and limiting simultaneous cooling of both resonators below one phonon.

%%%%%%%%%%%%%%%%%%%%%%%
\section{Dynamics}
\label{sec:Sec3}
%%%%%%%%%%%%%%%%%%%%%%%

We obtain the stationary mean fluctuation occupations of both resonators from the quantum Langevin equations linearized about the stationary coherent amplitudes, including cavity loss, mechanical damping, and OPA pump-phase noise.
For the pump-phase fluctuations, we extend the additive treatment in single-resonator optomechanics~\cite{Farman2013p1898,Mehmood2019p095502} to two resonators with a dynamical Ornstein--Uhlenbeck phase.
The optical input fluctuations are in the vacuum state, each resonator couples to an independent thermal reservoir with mechanical damping rate $\gamma_{j}$ and temperature $T_{j}$, for $j \in \{1, 2\}$, and the white noise $\zeta$ driving the pump phase is independent of these optical and mechanical reservoir noises.
We use the Brownian approximation, with momentum damping and white thermal forces~\cite{Genes2008p095009}.

We separate the mode operators as $\hat{a} = \alpha + \delta \hat{a}$ and $\hat{b}_{\mu} = \beta_{\mu} + \delta \hat{b}_{\mu}$ for $\mu \in \{ B , D \}$, where $\alpha$ and $\delta \hat{a}$ are the stationary cavity amplitude and optical fluctuation operator, and $\beta_{\mu}$ and $\delta \hat{b}_{\mu}$ are the stationary collective mechanical amplitudes and fluctuation operators.
For Brownian momentum damping and radiation-pressure-shifted detuning $\Delta$, the stationary coherent cavity and resonator amplitudes at the mean pump phase~\cite{Huang2009p013821,Yang2021p065203},
\begin{align}
	\begin{aligned}
		\alpha =&~ \frac{E}{\kappa_{\mathrm{d}}^{2} + \Delta^{2} - 4 G^{2}} \left( \kappa_{\mathrm{d}} - i \Delta + 2 G e^{i \theta_{0}} \right) , \\
		\beta_{j} =&~ \frac{g_{j}}{\omega_{j}} \lvert \alpha \rvert^{2} ,
	\end{aligned}
\end{align}
determine the operating point about which we linearize, and we obtain the collective amplitudes $\beta_{\mu}$ through the same bright--dark transformation as the mode operators.
The detuning,
\begin{align}
	\begin{aligned}
		\Delta =&~ \Delta_{\mathrm{c}} - 2 g_{\mathrm{B}} \beta_{\mathrm{B,R}} \\
		=&~ \Delta_{\mathrm{c}} - 2 \lvert \alpha \rvert^{2} \sum_{j = 1}^{2} \frac{g_{j}^{2}}{\omega_{j}} ,
	\end{aligned}
\end{align}
accounts for the mean mechanical displacement through the real part $\beta_{\mathrm{B,R}} = \operatorname{Re}\left[ \beta_{\mathrm{B}} \right]$ of the bright-mode amplitude.
Because the coherent cavity amplitude depends on the shifted detuning and the shift depends on the cavity intensity, a fixed drive detuning $\Delta_{\mathrm{c}}$ can admit several stationary solutions; we parametrize each branch by $\Delta$ and calculate $\Delta_{\mathrm{c}}$ from the mean mechanical displacement.

We neglect products of small optical, mechanical, and phase fluctuations about the strong coherent cavity field to obtain the linearized dynamics~\cite{Genes2008p095009,Yang2021p065203} with drift matrix $\bm{A}$ and noise vector $\bm{\eta}$,
\begin{align}
	\dot{\bm{q}} = \bm{A} \bm{q} + \bm{\eta} ,
\end{align}
for the fluctuation vector,
\begin{align}
	\bm{q} = \left( x , y , q_{\mathrm{B}} , p_{\mathrm{B}} , q_{\mathrm{D}} , p_{\mathrm{D}} , \vartheta \right)^{\mathsf{T}} ,
\end{align}
where the optical quadratures $x$ and $y$ and collective mechanical position and momentum quadratures $q_{\mu}$ and $p_{\mu}$ satisfy $\delta \hat{a} = ( x + i y ) / \sqrt{2}$ and $\delta \hat{b}_{\mu} = ( q_{\mu} + i p_{\mu} ) / \sqrt{2}$.

The optical, mechanical, and pump-phase fluctuations evolve with the drift matrix,
\begingroup
\setlength{\arraycolsep}{1pt}
\begin{align}
	\bm{A} = \begin{pmatrix}
		- \kappa_{-} & \phantom{-} \Delta_{+} & - 2 g_{\mathrm{B}} \alpha_{\mathrm{I}} & \phantom{-} 0 & \phantom{-} 0 & \phantom{-} 0 & \sqrt{2} f_{\mathrm{R}} \\
		- \Delta_{-} & - \kappa_{+} & \phantom{-} 2 g_{\mathrm{B}} \alpha_{\mathrm{R}} & \phantom{-} 0 & \phantom{-} 0 & \phantom{-} 0 & \sqrt{2} f_{\mathrm{I}} \\
		\phantom{-} 0 & \phantom{-} 0 & \phantom{-} 0 & \phantom{-} \omega_{\mathrm{B}} & \phantom{-} 0 & \phantom{-} J & \phantom{-} 0 \\
		\phantom{-} 2 g_{\mathrm{B}} \alpha_{\mathrm{R}} & \phantom{-} 2 g_{\mathrm{B}} \alpha_{\mathrm{I}} & - \omega_{\mathrm{B}} & - \gamma_{\mathrm{B}} & - J & - \gamma_{\mathrm{BD}} & \phantom{-} 0 \\
		\phantom{-} 0 & \phantom{-} 0 & \phantom{-} 0 & \phantom{-} J & \phantom{-} 0 & \phantom{-} \omega_{\mathrm{D}} & \phantom{-} 0 \\
		\phantom{-} 0 & \phantom{-} 0 & - J & - \gamma_{\mathrm{BD}} & - \omega_{\mathrm{D}} & - \gamma_{\mathrm{D}} & \phantom{-} 0 \\
		\phantom{-} 0 & \phantom{-} 0 & \phantom{-} 0 & \phantom{-} 0 & \phantom{-} 0 & \phantom{-} 0 & - \gamma_{\mathrm{P}}
	\end{pmatrix} ,
\end{align}
\endgroup
where the optical quadrature damping and mixing coefficients,
\begin{align}
	\begin{aligned}
		\kappa_{\pm} =&~ \kappa_{\mathrm{d}} \pm 2 G \cos \theta_{0} , \\
		\Delta_{\pm} =&~ \Delta \pm 2 G \sin \theta_{0} ,
	\end{aligned}
\end{align}
include opposite OPA contributions to the two quadrature damping rates, while both gain and phase affect the coherent cavity amplitude~\cite{Huang2009p013821}.
The optical coupling terms contain the imaginary and real parts $\alpha_{\mathrm{I}}$ and $\alpha_{\mathrm{R}}$ of the coherent cavity amplitude $\alpha$.
The phase-noise source coefficients,
\begin{align}
	\begin{aligned}
		f_{\mathrm{R}} =&~ 2 G \left( \alpha_{\mathrm{I}} \cos \theta_{0} - \alpha_{\mathrm{R}} \sin \theta_{0} \right) , \\
		f_{\mathrm{I}} =&~ 2 G \left( \alpha_{\mathrm{R}} \cos \theta_{0} + \alpha_{\mathrm{I}} \sin \theta_{0} \right) ,
	\end{aligned}
\end{align}
come from the first-order expansion of the pump exponential~\cite{Mehmood2019p095502}.
The optical phase-noise source has magnitude $2 \sqrt{2} G \lvert \alpha \rvert$; its effect on mechanical motion depends on the cavity response and radiation-pressure coupling.
The resonator damping rates $\gamma_{j}$ determine the bright-mode momentum-damping rate, cross-damping coefficient, and dark-mode momentum-damping rate,
\begin{align}
	\begin{aligned}
		\gamma_{\mathrm{B}} =&~ \frac{1}{g_{\mathrm{B}}^{2}} \left( g_{1}^{2} \gamma_{1} + g_{2}^{2} \gamma_{2} \right) , \\
		\gamma_{\mathrm{BD}} =&~ \frac{g_{1} g_{2}}{g_{\mathrm{B}}^{2}} \left( \gamma_{1} - \gamma_{2} \right) , \\
		\gamma_{\mathrm{D}} =&~ \frac{1}{g_{\mathrm{B}}^{2}} \left( g_{2}^{2} \gamma_{1} + g_{1}^{2} \gamma_{2} \right) .
	\end{aligned}
\end{align}
For equal damping $\gamma_{1} = \gamma_{2} = \gamma$, the cross-damping vanishes and both collective modes have damping rate $\gamma$; unequal damping couples their momenta through $\gamma_{\mathrm{BD}}$, even at mechanical degeneracy~\cite{Shkarin2014p013602}.
We restrict the stationary cooling calculations to gain below the optical parametric-instability threshold, $4 G^{2} < \kappa_{\mathrm{d}}^{2} + \Delta^{2}$~\cite{Huang2009p013821}.
To include the effect of coupling to the mechanics, we also require Hurwitz stability of the full drift matrix, with every eigenvalue having negative real part~\cite{Huang2009p013821,Yang2021p065203}.

The noise vector,
\begin{align}
	\bm{\eta} = \left( \sqrt{2 \kappa_{\mathrm{d}}} x_{\mathrm{in}} , \sqrt{2 \kappa_{\mathrm{d}}} y_{\mathrm{in}} , 0 , \xi_{\mathrm{B}} , 0 , \xi_{\mathrm{D}} , \sqrt{2 \Gamma_{\mathrm{P}}} \zeta \right)^{\mathsf{T}} ,
\end{align}
contains the optical input fluctuation quadratures $x_{\mathrm{in}}$ and $y_{\mathrm{in}}$ and collective thermal forces,
\begin{align}
	\begin{aligned}
		\xi_{\mathrm{B}} =&~ \frac{1}{g_{\mathrm{B}}} \left( g_{1} \xi_{1} + g_{2} \xi_{2} \right) , \\
		\xi_{\mathrm{D}} =&~ \frac{1}{g_{\mathrm{B}}} \left( g_{2} \xi_{1} - g_{1} \xi_{2} \right) ,
	\end{aligned}
\end{align}
which combine the independent resonator forces $\xi_{j}$~\cite{Yang2021p065203}.
The diffusion matrix,
\begin{align}
	\bm{D} = \begin{pmatrix}
		\kappa_{\mathrm{d}} & 0 & 0 & 0 & 0 & 0 & 0 \\
		0 & \kappa_{\mathrm{d}} & 0 & 0 & 0 & 0 & 0 \\
		0 & 0 & 0 & 0 & 0 & 0 & 0 \\
		0 & 0 & 0 & d_{\mathrm{B}} & 0 & d_{\mathrm{BD}} & 0 \\
		0 & 0 & 0 & 0 & 0 & 0 & 0 \\
		0 & 0 & 0 & d_{\mathrm{BD}} & 0 & d_{\mathrm{D}} & 0 \\
		0 & 0 & 0 & 0 & 0 & 0 & 2 \Gamma_{\mathrm{P}}
	\end{pmatrix} ,
\end{align}
contains the bright-mode momentum-diffusion coefficient, momentum cross-diffusion coefficient, and dark-mode momentum-diffusion coefficient,
\begin{align}
	\begin{aligned}
		d_{\mathrm{B}} =&~ \frac{1}{g_{\mathrm{B}}^{2}} \left( g_{1}^{2} d_{1} + g_{2}^{2} d_{2} \right) , \\
		d_{\mathrm{BD}} =&~ \frac{g_{1} g_{2}}{g_{\mathrm{B}}^{2}} \left( d_{1} - d_{2} \right) , \\
		d_{\mathrm{D}} =&~ \frac{1}{g_{\mathrm{B}}^{2}} \left( g_{2}^{2} d_{1} + g_{1}^{2} d_{2} \right) ,
	\end{aligned}
\end{align}
which combine the resonator momentum-diffusion coefficients $d_{j} = \gamma_{j} ( 2 n_{\mathrm{th} , j} + 1 )$, including the zero-point contribution, with thermal bath occupations $n_{\mathrm{th} , j} = [ e^{\hbar \omega_{j} / ( k_{\mathrm{B}} T_{j} )} - 1 ]^{- 1}$ at temperatures $T_{j}$.
We use this diffusion matrix to express the symmetrized noise correlations,
\begin{align}
	\frac{1}{2} \left\langle \left\{ \eta_{k} \left( t \right) , \eta_{l} \left( t^{\prime} \right) \right\} \right\rangle = D_{k l} \delta \left( t - t^{\prime} \right) ,
\end{align}
where $k$ and $l$ label the seven noise components, $\{ \hat{O}_{1} , \hat{O}_{2} \} = \hat{O}_{1} \hat{O}_{2} + \hat{O}_{2} \hat{O}_{1}$ defines the anticommutator, and $\langle \cdot \rangle$ averages over the joint state of the system and reservoirs and the classical phase-noise ensemble.
Different damping rates or bath temperatures can correlate the bright and dark thermal forces through the momentum cross-diffusion coefficient $d_{\mathrm{BD}}$, even at degeneracy.
The dark-mode equations contain no direct optical or phase-noise force; the optical controls and pump-phase fluctuations affect the dark mode through the exchange coupling $J$ and cross-damping coefficient $\gamma_{\mathrm{BD}}$.

For constant drive power, detuning, OPA gain, mean pump phase, and reservoir parameters, we propagate the initial fluctuations and the subsequent noise through the formal Langevin solution,
\begin{align}
	\bm{q} \left( t \right) = e^{\bm{A} t} \bm{q} \left( 0 \right) + \int_{0}^{t} d \tau \, e^{\bm{A} \left( t - \tau \right)} \bm{\eta} \left( \tau \right) ,
\end{align}
where $\bm{q} ( 0 )$ is the initial fluctuation vector.
We describe the second moments through the symmetrized covariance matrix~\cite{Genes2008p095009,Yang2021p065203},
\begin{align}
	 V_{k l} = \frac{1}{2} \left\langle \left\{ \delta q_{k} , \delta q_{l} \right\} \right\rangle ,
\end{align}
where $\delta q_{k} = q_{k} - \langle q_{k} \rangle$ describes fluctuations of the $k$th component of $\bm{q}$.
We calculate the time dependence of these second moments through the covariance evolution~\cite{Genes2008p095009},
\begin{align}
	\dot{\bm{V}} = \bm{A} \bm{V} + \bm{V} \bm{A}^{\mathsf{T}} + \bm{D} .
\end{align}
For initial fluctuations uncorrelated with subsequent reservoir noise, we average the symmetrized products to obtain the formal covariance solution~\cite{Genes2008p095009,Boyd1994},
\begin{align}
	\begin{aligned}
		\bm{V} \left( t \right) =&~ e^{\bm{A} t} \bm{V} \left( 0 \right) e^{\bm{A}^{\mathsf{T}} t} + \int_{0}^{t} d \tau \, e^{\bm{A} \tau} \bm{D} e^{\bm{A}^{\mathsf{T}} \tau} ,
	\end{aligned}
\end{align}
where we propagate the initial covariance in the first term and accumulate the optical, thermal, and pump-phase noise contributions in the integral.
Initially vanishing fluctuation means stay zero under the linearized dynamics.
The mean fluctuation occupations of the individual resonators $n_{j} \left( t \right) = \langle \delta \hat{b}_{j}^{\dagger} \delta \hat{b}_{j} \rangle$, with $\delta \hat{b}_{j} = \hat{b}_{j} - \beta_{j}$,
\begin{align}
	\begin{aligned}
		n_{1} \left( t \right) =&~ \frac{1}{g_{\mathrm{B}}^{2}} \left[ g_{1}^{2} N_{\mathrm{B}} \left( t \right) + g_{2}^{2} N_{\mathrm{D}} \left( t \right) + g_{1} g_{2} C \left( t \right) \right] , \\
		n_{2} \left( t \right) =&~ \frac{1}{g_{\mathrm{B}}^{2}} \left[ g_{2}^{2} N_{\mathrm{B}} \left( t \right) + g_{1}^{2} N_{\mathrm{D}} \left( t \right) - g_{1} g_{2} C \left( t \right) \right] ,
	\end{aligned}
\end{align}
depend on the collective occupations,
\begin{align}
	N_{\mu} \left( t \right) = \frac{1}{2} \left[ V_{q_{\mu} q_{\mu}} \left( t \right) + V_{p_{\mu} p_{\mu}} \left( t \right) - 1 \right] ,
\end{align}
and the sum of bright--dark position and momentum cross-covariances,
\begin{align}
	C \left( t \right) = V_{q_{\mathrm{B}} q_{\mathrm{D}}} \left( t \right) + V_{p_{\mathrm{B}} p_{\mathrm{D}}} \left( t \right) = 2 \operatorname{Re}\left[ c \left( t \right) \right] ,
\end{align}
where $c ( t ) = \langle \delta \hat{b}_{\mathrm{B}}^{\dagger} \delta \hat{b}_{\mathrm{D}} \rangle$ is the complex bright--dark coherence.

For Hurwitz-stable drift, the initial covariance decays and the noise integral converges to the stationary covariance $\bm{V}_{\mathrm{ss}} = \lim_{t \to \infty} \bm{V} ( t )$.
We project it onto each resonator's position and momentum to obtain the stationary occupations $n_{j}^{\mathrm{ss}} = \lim_{t \to \infty} n_{j} ( t )$,
\begin{align}
	\begin{aligned}
		n_{j}^{\mathrm{ss}} =&~ - \frac{1}{2} + \frac{1}{2} \int_{0}^{\infty} d t \sum_{k,l = 1}^{6} D_{k l} \sum_{r = 2 j - 1}^{2 j} K_{r k} \left( t \right) K_{r l} \left( t \right) \\
		&~ + \Gamma_{\mathrm{P}} \int_{0}^{\infty} d t \sum_{r = 2 j - 1}^{2 j} K_{r 7}^{2} \left( t \right) ,
	\end{aligned}
\end{align}
where the first integral accounts for optical vacuum fluctuations and thermal forces, and the second accounts for pump-phase noise through the mechanical response matrix,
\begin{align}
	\bm{K} \left( t \right) = \frac{1}{g_{\mathrm{B}}} \begin{pmatrix}
		0 & 0 & g_{1} & 0 & g_{2} & 0 & 0 \\
		0 & 0 & 0 & g_{1} & 0 & g_{2} & 0 \\
		0 & 0 & g_{2} & 0 & - g_{1} & 0 & 0 \\
		0 & 0 & 0 & g_{2} & 0 & - g_{1} & 0
	\end{pmatrix} e^{\bm{A} t} ,
\end{align}
whose rows give the position and momentum responses of resonator 1, $q_{1}$ and $p_{1}$, followed by those of resonator 2, $q_{2}$ and $p_{2}$, to the seven noise components.
These occupations count phonons about the displaced equilibria, with total mean occupations,
\begin{align}
	\left\langle \hat{b}_{j}^{\dagger} \hat{b}_{j} \right\rangle_{\mathrm{ss}} = \lvert \beta_{j} \rvert^{2} + n_{j}^{\mathrm{ss}} .
\end{align}
At fixed optical controls, mechanical parameters, and phase relaxation rate, the drift matrix does not depend on the phase-noise strength $\Gamma_{\mathrm{P}}$, and the pump-phase contribution grows linearly with that strength by linear covariance evolution~\cite{Boyd1994}, exactly within the additive pump-phase linearization~\cite{Mehmood2019p095502}.

%%%%%%%%%%%%%%%%%%%%%%%
\section{Cooling limits}
\label{sec:Sec4}
%%%%%%%%%%%%%%%%%%%%%%%

We study whether the driven cavity, with or without the OPA and its pump-phase noise, can maintain the mean fluctuation occupation of each resonator below one phonon about its displaced equilibrium.
The mechanical parameters, reservoirs, and optomechanical coupling ratios are fixed.

The dark-mode fluctuation occupation rate,
\begin{align}
	\begin{aligned}
		\dot{N}_{\mathrm{D}} \left( t \right) =&~ \frac{1}{2} d_{\mathrm{D}} - \gamma_{\mathrm{D}} V_{p_{\mathrm{D}} p_{\mathrm{D}}} \left( t \right) \\
		& - \gamma_{\mathrm{BD}} V_{p_{\mathrm{B}} p_{\mathrm{D}}} \left( t \right) - 2 J \operatorname{Im} \left[ c \left( t \right) \right] ,
	\end{aligned}
\end{align}
describes the increase in dark-mode occupation due to reservoir momentum diffusion at rate $d_{\mathrm{D}} / 2$, momentum damping, cross damping, and coherent exchange with the bright mode.
To test whether periodic optical modulation can overcome the stationary cooling restriction, we also consider controls, mean amplitudes, and covariances that repeat with period $\tau$, with drift matrix $\bm{A} ( t + \tau ) = \bm{A} ( t )$.
In a stationary state, the dark-mode occupation is constant; in a periodic state, it returns to the same value after each cycle~\cite{Mari2009p213603}, giving a vanishing average rate, $\overline{\dot{N}_{\mathrm{D}}} = 0$.
We use an overbar for stationary values or cycle averages after transient decay, with $\overline{n}_{j} = n_{j}^{\mathrm{ss}}$ for stationary operation.

We restrict finite stationary or bounded periodic covariances $\bm{V} ( t )$ with total mean fluctuation occupation,
\begin{align}
	M \left( t \right) = n_{1} \left( t \right) + n_{2} \left( t \right) = N_{\mathrm{B}} \left( t \right) + N_{\mathrm{D}} \left( t \right) ,
\end{align}
to physical states through the uncertainty condition~\cite{Simon1994p1567},
\begin{align}
	\bm{V} \left( t \right) + \frac{i}{2} \bm{\Omega} \succeq 0 ,
\end{align}
because the Brownian approximation does not guarantee physical covariances for arbitrary initial states.
Here, the commutator matrix $\bm{\Omega}$ has entries $\Omega_{k l} = - i \langle [ q_{k} , q_{l} ] \rangle$, with $\Omega_{7 l} = \Omega_{l 7} = 0$ because the classical phase fluctuation commutes with every component, and $\succeq 0$ means that the Hermitian matrix is positive semidefinite, with all eigenvalues nonnegative.
We limit the damping and exchange contributions using the instantaneous bounds on momentum variance, momentum correlation, and coherence,
\begin{align}
	\begin{aligned}
		V_{p_{\mathrm{D}} p_{\mathrm{D}}} \left( t \right) \leq&~ 2 N_{\mathrm{D}} \left( t \right) + 1 , \\
		\left\lvert V_{p_{\mathrm{B}} p_{\mathrm{D}}} \left( t \right) \right\rvert \leq&~ \sqrt{V_{p_{\mathrm{B}} p_{\mathrm{B}}} \left( t \right) V_{p_{\mathrm{D}} p_{\mathrm{D}}} \left( t \right)} \leq M \left( t \right) + 1 , \\
		\lvert c \left( t \right) \rvert \leq&~ \sqrt{N_{\mathrm{B}} \left( t \right) N_{\mathrm{D}} \left( t \right)} ,
	\end{aligned}
\end{align}
which follow from the position--momentum variance sum for the first bound and the Schur-complement criterion and Cauchy--Schwarz inequality~\cite{Boyd2004} for the correlation bounds.
We average these bounds in the dark-mode balance and, for periodic operation, use the cycle-average Cauchy--Schwarz inequality $\overline{\sqrt{N_{\mathrm{B}} N_{\mathrm{D}}}} \leq \sqrt{\overline{N}_{\mathrm{B}} \overline{N}_{\mathrm{D}}}$ to obtain the necessary balance,
\begin{align}
	\begin{aligned}
		\frac{d_{\mathrm{D}}}{2} \leq&~ \gamma_{\mathrm{D}} \left( 2 \overline{N}_{\mathrm{D}} + 1 \right) + \lvert \gamma_{\mathrm{BD}} \rvert \left( \overline{M} + 1 \right) \\
		& + 2 \lvert J \rvert \sqrt{\overline{N}_{\mathrm{D}} \left( \overline{M} - \overline{N}_{\mathrm{D}} \right)} .
	\end{aligned}
\end{align}
To express this restriction in terms of the total occupation alone, we maximize over its division between the bright and dark modes.
For a trial dark-mode occupation $0 \leq \nu \leq M$, we use the identity,
\begin{align}
	\left( 2 \nu - M \right)^{2} + 4 \nu \left( M - \nu \right) = M^{2} ,
\end{align}
to evaluate the largest damping and exchange contribution,
\begin{align}
	\begin{aligned}
		& \max_{0 \leq \nu \leq M} \left\{\gamma_{\mathrm{D}} \left( 2 \nu + 1 \right) + 2 \lvert J \rvert \sqrt{\nu \left( M - \nu \right)} \right\} \\
		& \qquad = \gamma_{\mathrm{D}} \left( M + 1 \right) + M \sqrt{\gamma_{\mathrm{D}}^{2} + J^{2}} ,
	\end{aligned}
\end{align}
and include the cross-damping bound to obtain the necessary condition,
\begin{align}
	\frac{d_{\mathrm{D}}}{2} \leq \left( \gamma_{\mathrm{D}} + \lvert \gamma_{\mathrm{BD}} \rvert \right) \left( \overline{M} + 1 \right) + \overline{M} \sqrt{\gamma_{\mathrm{D}}^{2} + J^{2}} .
\end{align}
If the reservoir momentum-diffusion contribution exceeds this maximum damping and exchange contribution, we exclude the assumed total mean fluctuation occupation.
Satisfying this condition does not establish cooling because a single physical covariance need not attain the bounds on momentum variance, momentum correlation, and coherence simultaneously.

Since the larger local occupation is at least half the sum, we obtain the local thermal-injection bound,
\begin{align}
	\max \left( \overline{n}_{1} , \overline{n}_{2} \right) \geq \max \left\{ 0 , \frac{\frac{d_{\mathrm{D}}}{2} - \gamma_{\mathrm{D}} - \lvert \gamma_{\mathrm{BD}} \rvert}{2 \left( \gamma_{\mathrm{D}} + \lvert \gamma_{\mathrm{BD}} \rvert + \sqrt{\gamma_{\mathrm{D}}^{2} + J^{2}} \right)} \right\} ,
\end{align}
where thermal injection refers to the increase in dark-mode occupation from reservoir momentum diffusion at rate $d_{\mathrm{D}} / 2$, including the zero-point contribution.
At fixed collective damping and momentum diffusion, we exclude simultaneous occupations below one for exchange strengths $\lvert J \rvert \leq J_{\mathrm{ex}}$, with exchange boundary,
\begin{align}
	J_{\mathrm{ex}} = \sqrt{\left[ \frac{d_{\mathrm{D}}}{4} - \frac{3}{2} \left( \gamma_{\mathrm{D}} + \lvert \gamma_{\mathrm{BD}} \rvert \right) \right]^{2} - \gamma_{\mathrm{D}}^{2}} ,
\end{align}
provided $d_{\mathrm{D}} / 4 - 3 ( \gamma_{\mathrm{D}} + \lvert \gamma_{\mathrm{BD}} \rvert ) / 2 \geq \gamma_{\mathrm{D}}$.
We obtain this boundary by requiring the local thermal-injection bound to reach one; otherwise, this bound excludes no exchange strength.
When the reservoir momentum-diffusion contribution dominates both damping contributions, the exchange boundary approaches $J_{\mathrm{ex}} \simeq d_{\mathrm{D}} / 4$.

\begin{figure}[!tbp]
	\centering
	\includegraphics[width=0.75	\columnwidth]{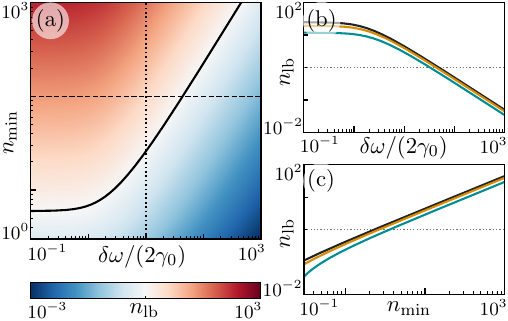}
	\caption{Uniform lower bound $n_{\mathrm{lb}}$ on $\max ( \overline{n}_{1} , \overline{n}_{2} )$.
		(a) $n_{\mathrm{lb}}$ at $\epsilon = 0.1$; the solid black exclusion boundary $n_{\mathrm{lb}} = 1$ separates the region above and to its left, where simultaneous subphonon cooling is excluded.
		(b), (c) Cuts along the dashed ($n_{\min} = 100$) and dotted ($\delta \omega / 2 \gamma_{0} = 10$) lines in (a), for $\epsilon = 0$ (black), $0.1$ (orange), and $0.3$ (teal); gray dotted lines mark $n_{\mathrm{lb}} = 1$.}
	\label{fig:Fig2}
\end{figure}

To account for uncertainty in the mechanical damping rates and bath temperatures, we allow each mechanical damping rate in the interval $[ ( 1 - \epsilon ) \gamma_{0} , ( 1 + \epsilon ) \gamma_{0} ]$ and each bath temperature at or above $T_{\min}$, with relative uncertainty $0 \leq \epsilon < 1$, reference damping rate $\gamma_{0} > 0$, and minimum bath temperature $T_{\min} > 0$.
We label the frequencies with $\omega_{2} \geq \omega_{1}$ and use the frequency separation $\delta \omega = \omega_{2} - \omega_{1}$ and minimum bath occupation $n_{\min} = [ e^{\hbar \omega_{2} / ( k_{\mathrm{B}} T_{\min} )} - 1 ]^{- 1}$ to bound the collective coefficients,
\begin{align}
	\begin{aligned}
		\lvert J \rvert \leq&~ \frac{\delta \omega}{2} , \\
		\gamma_{\mathrm{D}} \leq&~ \left( 1 + \epsilon \right) \gamma_{0} , \\
		\lvert \gamma_{\mathrm{BD}} \rvert \leq&~ \epsilon \gamma_{0} , \\
		\frac{d_{\mathrm{D}}}{2} \geq&~ \left( 1 - \epsilon \right) \gamma_{0} \left( n_{\min} + \frac{1}{2} \right) ,
	\end{aligned}
\end{align}
for every fixed coupling ratio.
We exclude occupations throughout the stated parameter ranges using the uniform lower bound,
\begin{align}
	\begin{aligned}
		\max \left( \overline{n}_{1} , \overline{n}_{2} \right) \geq&~  n_{\mathrm{lb}} \\
		=&~ \max \left\{ 0 , \frac{\left( 1 - \epsilon \right) \left( n_{\min} + \frac{1}{2} \right) - \left( 1 + 2 \epsilon \right)}{2 \left[ 1 + 2 \epsilon + \sqrt{\left( 1 + \epsilon \right)^{2} + \left( \frac{\delta \omega}{2 \gamma_{0}} \right)^{2}} \right]} \right\} ,
	\end{aligned}
\end{align}
which we obtain by bounding the numerator from below and the denominator from above.
At fixed minimum bath occupation and relative damping uncertainty, we exclude frequency separations $0 \leq \delta \omega \leq \delta \omega_{\mathrm{ex}}$, with separation boundary,
\begin{align}
	\begin{aligned}
		\delta \omega_{\mathrm{ex}} =&~ \gamma_{0} \Biggl\{ \biggl[ \left( 1 - \epsilon \right) \left( n_{\min} + \frac{1}{2} \right) \\
		& - 3 \left( 1 + 2 \epsilon \right) \biggr]^{2} - 4 \left( 1 + \epsilon \right)^{2} \Biggr\}^{1/2} ,
	\end{aligned}
\end{align}
when the minimum bath occupation satisfies
\begin{align}
	n_{\min} \geq \frac{5 + 8 \epsilon}{1 - \epsilon} - \frac{1}{2} .
\end{align}
When $ ( 1 - \epsilon ) n_{\min} \gg 1 + 2 \epsilon $, the separation boundary approaches $\delta \omega_{\mathrm{ex}} \simeq ( 1 - \epsilon ) \gamma_{0} n_{\min}$.
The required separation scales with the minimum reservoir momentum diffusion allowed by the parameter ranges, consistent with the established heating-dependent cooling-window scaling~\cite{Toros2021p023071,Piotrowski2023p1009}.
At fixed bath temperature, the minimum bath occupation depends on the higher mechanical frequency, and we must retain this dependence when determining the excluded interval along a frequency scan.
At $\epsilon = 0.1$, the exclusion boundary reaches $n_{\min} \simeq 5.94$ at degeneracy, Fig.~\ref{fig:Fig2}(a).
For zero damping uncertainty and $n_{\min} > 1 / 2$, the bound approaches $n_{\mathrm{lb}} = ( n_{\min} - 1 / 2 ) / 4$ when $\delta \omega \ll \gamma_{0}$ and decreases as $n_{\mathrm{lb}} \simeq \gamma_{0} ( n_{\min} - 1 / 2 ) / \delta \omega$ when $\delta \omega \gg \gamma_{0}$, Fig.~\ref{fig:Fig2}(b).
At fixed separation and damping uncertainty, the positive bound grows linearly with the minimum bath occupation, Fig.~\ref{fig:Fig2}(c).
Increasing the damping uncertainty reduces the lower bound and narrows the excluded separation interval.

We rule out simultaneous cooling of both mechanical modes to mean fluctuation occupations below one, $\max ( \overline{n}_{1} , \overline{n}_{2} ) < 1$, when the local thermal-injection bound for known parameters or the uniform bound for parameter ranges reaches one.
This exclusion holds for every drive power, detuning, OPA gain, mean phase, periodic optical modulation, and pump-phase-noise strength consistent with the stated assumptions, because the optical controls and pump-phase fluctuations affect the dark mode only through its coupling to the bright mode.

%%%%%%%%%%%%%%%%%%%%%%%
\section{Pump-phase-noise tolerance}
\label{sec:Sec5}
%%%%%%%%%%%%%%%%%%%%%%%

At fixed stable optical controls, we determine the noise amplitude compatible with both stationary occupations below one phonon.
We calculate the optical--mechanical response matrix,
\begin{align}
	\bm{X} \left( \omega \right) = \left( - i \omega \bm{I}_{6} - \bm{A}_{6} \right)^{- 1} ,
\end{align}
where $\bm{I}_{6}$ is the six-dimensional identity matrix and $\bm{A}_{6}$ is the optical--mechanical block of the drift matrix.
Using the additive pump-phase treatment~\cite{Farman2013p1898,Mehmood2019p095502} and phase-source column $\bm{b}_{\vartheta} = \left( \sqrt{2} f_{\mathrm{R}} , \sqrt{2} f_{\mathrm{I}} , 0 , 0 , 0 , 0 \right)^{\mathsf{T}}$, we calculate the added stationary optical and mechanical covariance for our two-resonator system,
\begin{align}
	\bm{V}_{\vartheta} = \int_{- \infty}^{\infty} \frac{d \omega}{2 \pi} \, \bm{X} \left( \omega \right) \bm{b}_{\vartheta} \bm{b}_{\vartheta}^{\mathsf{T}} \bm{X}^{\dagger} \left( \omega \right) S_{\vartheta}^{\left( 2 \right)} \left( \omega \right) ,
\end{align}
by filtering an arbitrary stationary phase spectrum through the coupled cavity and mechanical response~\cite{Gardiner2009}, retaining both resonances and their correlations within the additive linearized model.
For a fixed reference spectral shape $S_{0}^{\left( 2 \right)} \left( \omega \right)$ and dimensionless amplitude $\chi \geq 0$, we obtain the affine occupation response,
\begin{align}
	\begin{aligned}
		S_{\vartheta}^{\left( 2 \right)} \left( \omega \right) =&~ \chi S_{0}^{\left( 2 \right)} \left( \omega \right) , \\
		n_{j}^{\mathrm{ss}} \left( \chi \right) =&~ n_{j}^{\mathrm{ss}} \left( 0 \right) + \chi w_{j}^{\left( \chi \right)} ,
	\end{aligned}
\end{align}
where the stationary occupation at zero noise amplitude $n_{j}^{\mathrm{ss}} \left( 0 \right)$ includes thermal forces and optical vacuum fluctuations, and the response coefficient $w_{j}^{\left( \chi \right)} \geq 0$ gives the occupation increase due to the reference spectrum.
With these controls, both mean mechanical fluctuation occupations are below one if the noise amplitude is below the threshold,
\begin{align}
	\chi_{\mathrm{th}} = \min_{j : w_{j}^{\left( \chi \right)} > 0} \frac{1 - n_{j}^{\mathrm{ss}} \left( 0 \right)}{w_{j}^{\left( \chi \right)}} ,
\end{align}
provided both occupations without pump-phase noise are below one.
If pump-phase noise adds no occupation to a resonator, its occupation imposes no noise-amplitude threshold; if it adds none to either resonator, the threshold is unbounded within this model.
If either occupation already reaches one without pump-phase noise, adding this noise cannot restore simultaneous cooling below one.
For the more occupied resonator without pump-phase noise, the occupation margin $1 - \max_{j} n_{j}^{\mathrm{ss}} \left( 0 \right)$ is at most one minus our local thermal-injection bound; dividing this margin by its response coefficient gives an upper bound on the noise threshold when that coefficient is positive.
As our local thermal-injection bound approaches one from below at the exclusion boundary, the occupation margin closes, allowing less pump-phase heating.
We define the optimized threshold as the supremum of this threshold over allowed stable controls.
If the bare cavity already cools both modes below one, we can set the OPA gain to zero, $G = 0$, to remove pump-phase heating, leaving no finite universal threshold.

For the Ornstein--Uhlenbeck phase process, we calculate the occupation response coefficient $w_{j}^{\left( \Gamma \right)}$ per unit phase-noise strength from the spectral covariance integral.
This coefficient has units of time and equals, by Parseval's identity, the time integral of the squared position and momentum responses to the phase-noise input.
We obtain the phase-noise-strength threshold,
\begin{align}
	\Gamma_{\mathrm{P} , \mathrm{th}} = \min_{j : w_{j}^{\left( \Gamma \right)} > 0} \frac{1 - n_{j}^{\mathrm{ss}} \left( 0 \right)}{w_{j}^{\left( \Gamma \right)}} .
\end{align}

When the response is concentrated near the first mechanical frequency $\omega_{1}$, the threshold approaches a constant for $\gamma_{\mathrm{P}} \ll \omega_{1}$ and scales as $\Gamma_{\mathrm{P} , \mathrm{th}} \propto \gamma_{\mathrm{P}}^{2}$ for $\gamma_{\mathrm{P}} \gg \omega_{1}$.
For separated resonances, we must account for the noise spectrum near both mechanical frequencies rather than the total phase variance alone~\cite{Rabl2009p063819}.
At sufficiently slow phase relaxation, quasistatic radiation-pressure displacements invalidate the resonance-only estimate.

%%%%%%%%%%%%%%%%%%%%%%%
\section{Discussion}
\label{sec:Sec6}
%%%%%%%%%%%%%%%%%%%%%%%
We study whether the OPA can reduce both mean mechanical fluctuation occupations below one phonon at a cavity-drive power where the bare cavity cannot, and how pump-phase noise limits this advantage.

Motivated by experimental demonstrations of radiation-pressure cooling~\cite{Gigan2006p67,Arcizet2006p71}, we adopt from a two-mode cavity-cooling calculation without an OPA~\cite{Genes2008p095009} the mechanical frequency $\omega_{1} / ( 2 \pi ) = 10 \, \mathrm{MHz}$, masses $m_{j} = 250 \, \mathrm{ng}$, mechanical damping rates $\gamma_{j} / ( 2 \pi ) = 100 \, \mathrm{Hz}$, bath temperatures $T_{j} = T = 0.6 \, \mathrm{K}$, drive wavelength $1064 \, \mathrm{nm}$, cavity length $L = 1 \, \mathrm{mm}$, finesse $\mathcal{F} = 150000$, and drive power $P = 30 \, \mathrm{mW}$.
We calculate the amplitude decay rate $\kappa_{\mathrm{d}} = 0.0499654 \omega_{1}$ from their cavity length and finesse and assume equal displacement slopes, with single-photon coupling strengths $g_{j} = ( \omega_{\mathrm{L}} / L ) \sqrt{\hbar / ( 2 m_{j} \omega_{j} )}$~\cite{Aspelmeyer2014p1391}.

Experimental control of the cavity response through the OPA gain and pump phase has been demonstrated~\cite{Liu2025p2578}.
We evaluate pump-phase heating using an Ornstein--Uhlenbeck spectrum with test noise strength $\Gamma_{\mathrm{P}} / ( 2 \pi ) = 0.03 \, \mathrm{Hz}$ and relaxation rate $\gamma_{\mathrm{P}} = 0.01 \omega_{1}$.
We restrict the bandwidth searches to phase variance $\Gamma_{\mathrm{P}} / \gamma_{\mathrm{P}} < 0.01$ to maintain the validity of our small-phase expansion.

We minimize the larger stationary mean fluctuation occupation $\max ( n_{1}^{\mathrm{ss}} , n_{2}^{\mathrm{ss}} )$ over optical controls below the optical parametric-instability threshold, $4 G^{2} < \kappa_{\mathrm{d}}^{2} + \Delta^{2}$, requiring Hurwitz stability of the full drift matrix.
Our search ranges cover shifted detunings $0.005 \leq \Delta / \omega_{1} \leq 5$, OPA gains below $99.5 \%$ of the optical threshold, and mean pump phases $0 \leq \theta_{0} < 2 \pi$.
In separation scans, we hold $\omega_{1}$ constant and vary $\omega_{2} \geq \omega_{1}$, with normalized separation $s = \delta \omega / \omega_{1}$.
Quoted powers count only the cavity drive and exclude the OPA pump.
After local refinement, we check the OPA controls with independent starts and separate low-detuning searches; these optima are searched values, not certificates of global optimality.
We verify the OPA occupation upper bounds in Table~\ref{tab:witnesses} using Lyapunov witnesses and exact rational arithmetic~\cite{Boyd1994}.
Using the respective published parameters, we validate our numerical model against two-mode cooling at $G = 0$ and constant linearized coupling~\cite{Genes2008p095009}, and reproduce single-resonator OPA cooling minima at $g_{2} = 0$ and $\Gamma_{\mathrm{P}} = 0$~\cite{Huang2009p013821}.

\begin{figure}[!tbp]
\centering
\includegraphics[width=0.75	\columnwidth]{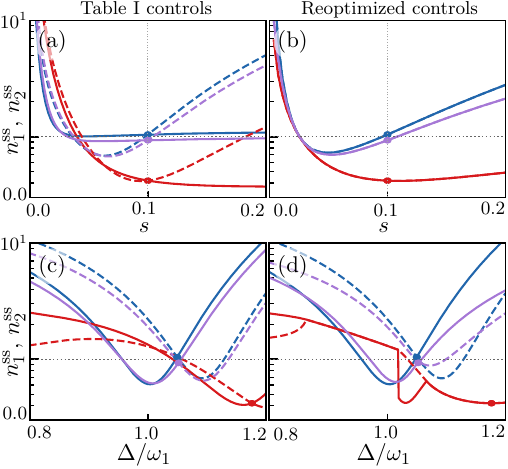}
\caption{Stationary mean fluctuation occupations versus (a,b) normalized frequency separation $s$ and (c,d) normalized detuning $\Delta / \omega_{1}$ at $s = 0.1$.
Left panels use the Table~\ref{tab:witnesses} controls without reoptimization; right panels optimize the controls at each point.
Blue, red, and purple curves show no OPA, noiseless OPA, and noisy OPA; solid and dashed curves show resonators 1 and 2.
Dots mark the selected operating points; dotted lines mark one phonon and $s = 0.1$.}
\label{fig:Fig3}
\end{figure}

At cavity-drive power $P = 30 \, \mathrm{mW}$, we compare stationary mean fluctuation occupations of the first (solid) and second (dashed) mechanical resonators without the OPA (blue), with noiseless OPA (red), and with noisy OPA (purple), Fig.~\ref{fig:Fig3}.
At each frequency separation in Fig.~\ref{fig:Fig3}(b), we minimize the larger occupation over detuning and the available OPA gain and mean pump phase.
We choose $s = 0.1$, corresponding to frequency ratio $\omega_{2} / \omega_{1} = 1.1$, to demonstrate simultaneous cooling below one phonon with both noiseless and noisy OPA where the bare cavity cannot reach it at the same drive power.
At this separation, we vary detuning in Fig.~\ref{fig:Fig3}(d), optimizing the OPA gain and mean pump phase at each point.
For comparison, we keep each case's Table~\ref{tab:witnesses} detuning, gain, and mean pump phase constant while varying separation in Fig.~\ref{fig:Fig3}(a), and keep gain and phase constant while varying detuning in Fig.~\ref{fig:Fig3}(c).
Our searched minimum decreases from $1.0437$ without the OPA to $0.4191$ with it, a reduction of about $60 \%$, with the selected operating points summarized in Table~\ref{tab:witnesses}.
Pump-phase noise raises this minimum to $0.9322$ after reoptimizing the controls, allowing both resonators to reach occupations below one.
For the bare cavity at $s = 0.1$, we certify the exclusion of simultaneous occupations below one for every real shifted detuning and drive power $0 \leq P \leq 30 \, \mathrm{mW}$ using occupation polynomials, Hurwitz tests, Bernstein subdivision, and interval arithmetic~\cite{Farouki2012p379,Moore2009}.

\begin{table}[!htbp]
	\caption{Operating points marked in Fig.~\ref{fig:Fig3} at $P = 30 \, \mathrm{mW}$ and $\gamma_{\mathrm{P}} = 0.01 \omega_{1}$.}
	\label{tab:witnesses}
	\begin{ruledtabular}
		\begin{tabular}{lccc}
			& no OPA & OPA & noisy OPA\\
			$s = \delta \omega / \omega_{1}$ & $0.1$ & $0.1$ & $0.1$\\
			$\Delta / \omega_{1}$ & $1.049667$ & $1.176215$ & $1.052030$\\
			$G / \kappa_{\mathrm{d}}$ & $0$ & $5.479918$ & $0.776778$\\
			$\theta_{0} / \pi$ & --- & $1.538023$ & $1.508446$\\
			$\Gamma_{\mathrm{P}} / ( 2 \pi )$ (Hz) & $0$ & $0$ & $0.03$\\
			$n_{j}^{\mathrm{ss}}$ & $\simeq 1.043734$ & $< 0.419099$ & $< 0.932245$\\
		\end{tabular}
	\end{ruledtabular}
\end{table}

\begin{figure}[!tbp]
\centering
\includegraphics[width=0.75	\columnwidth]{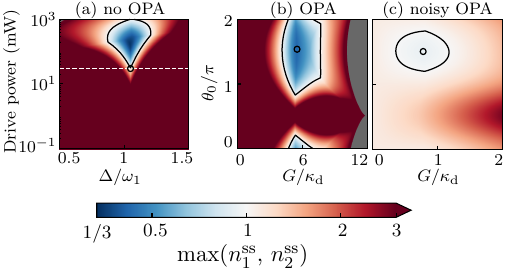}
\caption{Larger stationary occupation for (a) no OPA, (b) noiseless OPA, and (c) noisy OPA.
Black contours mark one phonon and circles mark the selected points from Fig.~\ref{fig:Fig3}.
The white dashed line in (a) marks $P = 30 \, \mathrm{mW}$, the dark gray area in (b) marks instability or violation of the optical threshold condition.}
\label{fig:Fig4}
\end{figure}

We extend the drive-power search to determine whether stronger driving improves bare-cavity cooling and how much power it requires to match the selected noiseless OPA, Fig.~\ref{fig:Fig4}(a).
At normalized frequency separation $s = 0.1$, our detuning-optimized bare-cavity occupation crosses one phonon at cavity-drive power $P \simeq 31.40 \, \mathrm{mW}$ and matches the selected noiseless-OPA occupation $\max ( n_{1}^{\mathrm{ss}} , n_{2}^{\mathrm{ss}} ) = 0.4191$ at $P = 92.02 \, \mathrm{mW}$, a drive-power ratio $P / ( 30 \, \mathrm{mW} ) \simeq 3.07$.
Further optimization over power gives a searched minimum occupation $\max ( n_{1}^{\mathrm{ss}} , n_{2}^{\mathrm{ss}} ) = 0.3415$ at cavity-drive power $P = 176.27 \, \mathrm{mW}$; increasing the drive power beyond $P \simeq 1.0275 \, \mathrm{W}$ raises the larger occupation above one, $\max ( n_{1}^{\mathrm{ss}} , n_{2}^{\mathrm{ss}} ) > 1$, despite stable dynamics.
We map the OPA gain and mean pump phase at cavity-drive power $P = 30 \, \mathrm{mW}$, normalized frequency separation $s = 0.1$, and each case's selected detuning to show that the chosen gain minimizes the larger stationary mean fluctuation occupation within the sampled controls, Fig.~\ref{fig:Fig4}(b) and Fig.~\ref{fig:Fig4}(c).
The black one-phonon contours enclose simultaneous cooling below one and close within both gain ranges, showing that increasing gain eventually worsens cooling at these detunings.
With pump-phase noise, we obtain cooling below one at weaker gains because stronger amplification also increases the phase-noise source.
The OPA reduces the cavity-drive power required for the selected occupation.

\begin{figure}[!htbp]
\centering
\includegraphics[width=0.75	\columnwidth]{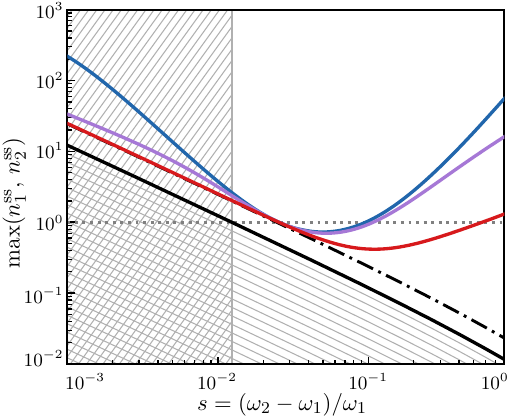}
\caption{Larger stationary occupation versus $s$. Thermal-injection bound (solid black), twice the bound (dash-dotted), and occupations optimized at $P = 30~\mathrm{mW}$ without the OPA (blue), with a noiseless OPA (red), and with $\Gamma_{\mathrm{P}} / 2 \pi = 0.03~\mathrm{Hz}$ (purple).
The dotted line marks one phonon.
Hatching parallel to the bound marks excluded occupations; perpendicular hatching marks $s \leq s_{\mathrm{ex}}$, where simultaneous subphonon cooling is excluded.} 
\label{fig:Fig5}
\end{figure}

We show our local thermal-injection bound (black) in Fig.~\ref{fig:Fig5}, excluding occupations below it (parallel gray lines) and simultaneous cooling below one phonon at normalized separations $s \leq s_{\mathrm{ex}} \simeq 0.0123952$ (perpendicular gray lines).
For our parameters, increasing separation strengthens bright--dark exchange and lowers dark-mode momentum diffusion, making the bound strictly decreasing while positive.
At separation $s = 0.0255$, detuning $\Delta = 1.012015 \omega_{1}$, gain $G = 0.497195 \kappa_{\mathrm{d}}$, and mean pump phase $\theta_{0} = 0.037511 \pi$, we verify both OPA occupations below $0.998770$ using Lyapunov witnesses and exact rational arithmetic, placing the cooling onset between $s_{\mathrm{ex}}$ and this point within a factor of $2.0573$.
We give rounded controls here and retain the exact verification inputs in the data files.
Our optimized occupations give approximate simultaneous-cooling windows $0.0255 \lesssim s \lesssim 0.0957$ without the OPA (blue), $0.0255 \lesssim s \lesssim 0.5689$ with noiseless OPA (red), and $0.0255 \lesssim s \lesssim 0.1080$ with noisy OPA (purple).
At the sampled separations $0.001 \leq s \leq 0.02$, our optimized noiseless-OPA occupation differs by less than $2 \%$ from twice our thermal-injection bound (dash-dotted).
We conjecture that the competition between bright-mode cooling and dark-mode extraction accounts for this agreement~\cite{Genes2008p095009,Shkarin2014p013602,Piotrowski2023p1009} and examine it by approximating the optical response as passive bright-mode occupation damping at rate $\Gamma_{\mathrm{B}}$.
Neglecting residual optical heating, motivated by its suppression with the OPA~\cite{Yang2022p2100494}, and taking symmetric coupling, equal mechanical damping rates $\gamma \ll \lvert J \rvert$, and equal bath occupations $n_{\mathrm{th}} \gg 1$, we obtain equal stationary occupations,
\begin{align}
	n_{1}^{\mathrm{ss}} = n_{2}^{\mathrm{ss}} \simeq \frac{\gamma n_{\mathrm{th}}}{2 \lvert J \rvert} \left( \frac{4 \lvert J \rvert}{\Gamma_{\mathrm{B}}} + \frac{\Gamma_{\mathrm{B}}}{4 \lvert J \rvert} \right) ,
\end{align}
that combine our leading thermal-injection bound $\gamma n_{\mathrm{th}} / ( 2 \lvert J \rvert )$ with the factor $x + 1 / x \geq 2$, where $x = \Gamma_{\mathrm{B}} / ( 4 \lvert J \rvert )$, giving a leading-order minimum twice our bound at bright-mode optical damping rate $\Gamma_{\mathrm{B}} = 4 \lvert J \rvert$.
The competing inverse-damping and damping contributions also appear in strong-coupling sideband cooling~\cite{Dobrindt2008p263602} and cooling through a damped mechanical resonator~\cite{Lai2018p023860}.
In our passive approximation, this leading-order optimum coincides with the exceptional point of the bright--dark pair, where its two amplitude eigenvalues coalesce and excitation exchange changes from oscillatory to overdamped~\cite{Dolfo2018p025005}.

\begin{figure}[!tbp]
\centering
\includegraphics[width=0.75	\columnwidth]{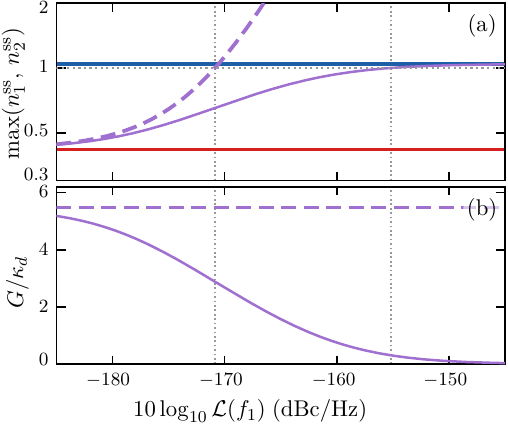}
\caption{(a) Larger stationary occupation and (b) OPA gain versus pump-phase-noise level at $s = 0.1$, $P = 30 \, \mathrm{mW}$, and $\gamma_{\mathrm{P}} = 0.01 \omega_{1}$, with the noiseless-OPA controls of Table~\ref{tab:witnesses} fixed (dashed purple) or reoptimized (solid purple).
Blue and red lines: bare-cavity and noiseless-OPA occupations; horizontal dotted line: one phonon.
Vertical dotted lines: thresholds, $- 170.9$ (fixed) and $- 155.2 \, \mathrm{dBc/Hz}$ (reoptimized).}
\label{fig:Fig6}
\end{figure}

We evaluate how reoptimizing the optical controls extends simultaneous cooling under pump-phase noise by comparing occupations at constant noiseless-OPA controls with those minimized over detuning, gain, and mean pump phase at each noise strength, Fig.~\ref{fig:Fig6}(a).
For comparison with measured noise, we use the single-sideband level $\mathcal{L} \left( f \right) = S_{\vartheta}^{\left( 2 \right)} \left( 2 \pi f \right)$ at offset frequency $f$ from the pump carrier and express it in dBc/Hz as $10 \log_{10} \mathcal{L} \left( f \right)$~\cite{Kippenberg2013p015019}.
At phase relaxation rate $\gamma_{\mathrm{P}} = 0.01 \omega_{1}$, we obtain the threshold level at mechanical frequency $f_{1} = \omega_{1} / ( 2 \pi ) = 10 \, \mathrm{MHz}$,
\begin{align}
	\mathcal{L}_{\mathrm{th}} \left( f_{1} \right) = \frac{2 \Gamma_{\mathrm{P} , \mathrm{th}}}{\gamma_{\mathrm{P}}^{2} + \omega_{1}^{2}} ,
\end{align}
from the Ornstein--Uhlenbeck spectrum, whose full frequency dependence we retain in the occupation calculation.
Adding pump-phase noise at the controls selected for noiseless OPA gives threshold level $10 \log_{10} \mathcal{L}_{\mathrm{th}} \left( f_{1} \right) = - 170.9 \, \mathrm{dBc/Hz}$; reoptimizing the controls raises it to $- 155.2 \, \mathrm{dBc/Hz}$ at attained noise-strength threshold $\Gamma_{\mathrm{P} , \mathrm{th}} / ( 2 \pi ) = 0.09485 \, \mathrm{Hz}$.
We attain this threshold at detuning $\Delta = 1.049925 \omega_{1}$, gain $G = 0.30761 \kappa_{\mathrm{d}}$, and mean pump phase $\theta_{0} = 1.50799 \pi$.
Our selected noisy-OPA point in Table~\ref{tab:witnesses} has noise level $10 \log_{10} \mathcal{L} \left( f_{1} \right) = - 160.2 \, \mathrm{dBc/Hz}$ and threshold level $10 \log_{10} \mathcal{L}_{\mathrm{th}} \left( f_{1} \right) = - 157.7 \, \mathrm{dBc/Hz}$ at constant controls.
By reducing gain as noise increases, Fig.~\ref{fig:Fig6}(b), we sacrifice noiseless cooling but suppress pump-phase heating, extending the noise tolerance as the optimized occupation approaches the bare-cavity value.

\begin{figure}[!tbp]
	\centering
	\includegraphics[width=0.75	\columnwidth]{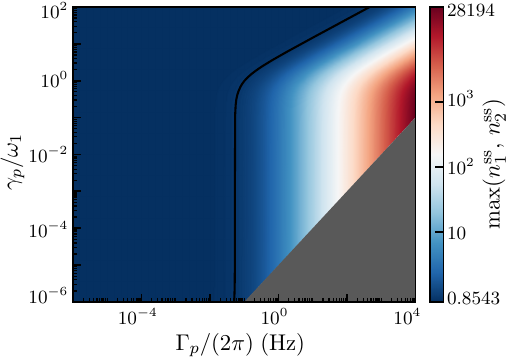}
	\caption{Larger stationary occupation versus pump-phase-noise strength and relaxation rate at the noisy-OPA controls in Table~\ref{tab:witnesses}.
The black contour marks one phonon and the dark gray region marks the excluded phase variance $\Gamma_{\mathrm{P}} / \gamma_{\mathrm{P}} \geq 0.01$.
The logarithmic colorbar spans the occupations outside the excluded region.}
	\label{fig:Fig7}
\end{figure}

We vary the pump-phase-noise strength and relaxation rate at constant optical controls to determine how the noise spectrum limits simultaneous cooling, Fig.~\ref{fig:Fig7}.
We use the noisy-OPA operating point in Table~\ref{tab:witnesses}, whose noise-strength threshold is $\Gamma_{\mathrm{P} , \mathrm{th}} / ( 2 \pi ) = 0.05371 \, \mathrm{Hz}$ at phase relaxation rate $\gamma_{\mathrm{P}} = 0.01 \omega_{1}$.
Along the one-phonon boundary, the phase-fluctuation spectral density $S_{\vartheta}^{\left( 2 \right)} \left( \omega_{1} \right)$ varies between $1.48 \times 10^{- 16}$ and $1.71 \times 10^{- 16} \, \mathrm{rad}^{2} / \mathrm{Hz}$ over relaxation rates $10^{- 3} \leq \gamma_{\mathrm{P}} / \omega_{1} \leq 100$.
The noise-strength threshold is nearly constant below the mechanical frequency in this range and increases as $\Gamma_{\mathrm{P} , \mathrm{th}} \propto \gamma_{\mathrm{P}}^{2}$ above it, consistent with a limit on noise near the mechanical resonances rather than total phase variance.

%%%%%%%%%%%%%%%%%%%%%%%
\section{Conclusion}
\label{sec:Sec7}
%%%%%%%%%%%%%%%%%%%%%%%

We derived a thermal-injection bound on the simultaneous mean fluctuation occupations of two mechanical modes sharing one optical mode, retaining the optical dynamics, parametric amplification, its pump-phase noise, and stationary or periodic optical controls.
For Brownian reservoirs and fixed mechanical parameters and coupling ratios, our bound excludes simultaneous cooling below one phonon inside explicit exchange and frequency-separation boundaries for physical stationary or bounded periodic covariances.
The exclusion holds for every optical control within these assumptions because the controls reach the dark mode only through the bright mode, and the required separation grows with thermal injection.
Our bound also limits the occupation margin available for pump-phase heating, while the response to the full noise spectrum determines the corresponding noise tolerance.

Using published dimensional parameters and a selected mechanical frequency ratio, we bracketed the cooling onset between our exclusion boundary and a verified cooling point.
We verified simultaneous cooling below one with noiseless and noisy OPA and showed that every stable stationary bare-cavity setting fails at the same or lower cavity-drive powers.
Near degeneracy, our optimized noiseless-OPA occupations lie close to twice our bound, a factor that a passive bright-mode estimate reproduces at leading order, with its optimum at the exceptional point of the bright--dark pair.
We conjecture that competition between bright-mode cooling and dark-mode extraction, captured by this estimate, explains the agreement in the full noiseless-OPA system.
Reoptimizing toward weaker gain improves pump-phase-noise tolerance at the expense of noiseless cooling; in the resonance-dominated regime, this tolerance depends on noise near the mechanical frequencies.

Our bound can guide the selection of mechanical frequencies by identifying separations where optical control cannot overcome thermal injection under the stated assumptions, and our noise-tolerance analysis translates the available occupation margin into a pump-phase-noise requirement.

%%%%%%%%%%%%%%%%%%%%%%% Backmatter %%%%%%%%%%%%%%%%%%%%%%%

%%%%%%%%%%%%%%%%%%%%%%%
\section*{Acknowledgements}
%%%%%%%%%%%%%%%%%%%%%%%
B.M.R.L. acknowledges the support and hospitality of the Department of Physics and Astronomy at the University of New Mexico as an affiliate visiting colleague.

%%%%%%%%%%%%%%%%%%%%%%%
\section*{Funding}
%%%%%%%%%%%%%%%%%%%%%%%
This work received no funding.

%%%%%%%%%%%%%%%%%%%%%%%
\section*{Data Availability Statement}
%%%%%%%%%%%%%%%%%%%%%%%
The supporting data are available from the corresponding author upon reasonable request.

%%%%%%%%%%%%%%%%%%%%%%%
\section*{Disclosures}
%%%%%%%%%%%%%%%%%%%%%%%
The authors declare no conflicts of interest.

%%%%%%%%%%%%%%%%%%%%%%%
\section*{Tool and Computational Resource}
%%%%%%%%%%%%%%%%%%%%%%%
We used Claude Science with the OpenAlex API for literature searches.
We used OpenAI GPT-6 Astra and Claude Opus 5.5 as adversarial reviewers to improve clarity and language.
We used OpenAI Codex to develop and revise the numerical, plotting, and verification scripts.
We take full responsibility for the accuracy, integrity, and attribution of the final work.

%%%%%%%%%%%%%%%%%%%%%%% References %%%%%%%%%%%%%%%%%%%%%%%

%\bibliography{references}

\end{document}